# Dimensioning of HTS Toroidal Field Coils Winding Pack for High-Field Tokamaks: Methodology and Application to the SF-Plant

L. Pittaluga, A. Torre, T. Auclair, A. Stojcheski, B. Boudes, Q. Le Coz, E. Nardon, and F. Lebon

***Abstract*—This paper presents a 0D methodology for the preliminary design of Toroidal Field (TF) coils, with a specific emphasis on Winding Pack (WP) sizing for compact, high-field tokamak devices. In the early stages, when available data are limited, traditional 3D Finite Element (FE) models are often computationally prohibitive for rapid parametric optimization. To address this, a semi-analytical design approach using the MADMACS toolbox, developed by CEA-IRFM, is employed. This work provides an overview of recent updates to MADMACS, specifically the integration of High Temperature Superconductor (HTS) models which are essential to withstand the extreme magnetic fields and operating currents. Two HTS cable configurations (stacked and twisted-tape) are analysed and compared. Finally, this methodology is applied within the framework of the SupraFusion PEPR program to the SF-Plant project, a conceptual high-field fusion device (with $P_{\text{fus}} \sim 2$ GW and $B_0 \sim 8.5$ T) aimed at assessing the feasibility of high-field reactors and proposing solutions to the major challenges of economically competitive fusion machines. The paper demonstrates the effectiveness of the proposed tool in dimensioning a viable TF winding pack for the SF-Plant in a bucking configuration.**

## I. INTRODUCTION

WITHIN the framework of the SupraFusion PEPR program [1], the feasibility of a high-field fusion power plant is being investigated. The objective is the design of an economically viable compact machine for large-scale power production. The latest proposed baseline for the SF-Plant tokamak [2] features the same $R_0$ as ITER, but is slightly more compact and generates four times the fusion power thanks to a higher magnetic field. Its main characteristics are summarised in Table I.

This work was supported by the French Government, managed by the National Research Agency (ANR), through the France 2030 Program, under Reference ANR-24-EXSF-0005 and ANR-24-EXSF-0003.

L. Pittaluga, T. Auclair, and B. Boudes are with the Aix-Marseille Université, 13453 Marseille, France, and also with the CEA/DRF/IRFM, 13108 Saint-Paul-Lez-Durance, France (e-mail: laura.pittaluga@cea.fr).

A. Torre, Q. Le Coz, and E. Nardon are with the CEA/DRF/IRFM, 13108 Saint-Paul-Lez-Durance, France.

A. Stojcheski is with Université Côte d’Azur, CNRS, INRIA Castor, LJAD, 06108 Nice, France.

F. Lebon is with the Aix-Marseille Université, CNRS, Centrale Marseille, LMA, 13453 Marseille, France.

TABLE I
SF-PLANT MAIN DATA AND INITIAL BASELINE

| Quantity | Description | Value |
| --- | --- | --- |
| $a$ | Minor radius | 1.65 m |
| $R_0$ | Major radius | 6.00 m |
| $A$ | Plasma aspect ratio | 3.65 |
| $B_0$ | On-axis toroidal magnetic field | 8.525 T |
| $P_{\text{fus}}$ | Fusion power | 2000 MW |
| $P_{\text{el}}$ | Net electrical power | 845 MWe |

Increasing the overall magnetic field enlarges the plasma stability domain and boosts the fusion power by enabling higher density and ion temperature. Conversely, it plays a restrictive role on the radial build of the machine: thicker structures are required to withstand the resulting stronger electromagnetic forces, making the magnets a key design bottleneck. However, as highlighted in previous studies [3], [4], [5], this limitation applies primarily to conventional tokamak architectures. Exploring alternative paths in fusion reactor concepts opens up new possibilities for compact machines (e.g., $R_0 < 4$ m). Consequently, several innovative design choices were adopted for the SF-Plant conceptualisation:

- Implementation of High-Temperature Superconductor (HTS) technology, replacing the traditional Low-Temperature Superconductors (LTS);
- Adoption of a bucking configuration rather than a wedging one;
- Use of high-performance CHSN01 steel instead of the usual 316LN, increasing Tresca limit to 1000 MPa.

Although the technological maturity of these solutions is still evolving, exploring their potential is highly relevant during the preliminary design phase. In this initial stage, pre-conceptual design tools are essential to establish a baseline. The global architectural layout of the machine was generated using D0FUS [6], a system code which provided the boundary conditions for the subsequent engineering of the tokamak subsystems.

This paper focuses on the conceptual design of the Toroidal Field (TF) coil Winding Pack (WP) of SF-Plant. This has been carried out using the MAgnet Design MACroscopic Simulator (MADMACS), a pre-design tool developed by CEA-IRFM to quickly assess the compliance of TF coils against electromagnetic loads and hotspot criteria. Given the unique features of SF-Plant, MADMACS has been enhanced to accommodate the innovative requirements. Thus, this work first illustrates the tool’s new capabilities. Then, the methodology is applied to the SF-Plant case study.

## II. UPGRADES TO MADMACS-TF

The tool methodology and workflow have been already detailed in other papers [7], [8]. In this part, only the newly implemented modules are presented.

### *A. HTS Scaling Law Integration*

The properties of REBCO (Rare-Earth Barium Copper Oxide) tapes are more complex than the typical LTS ones. In addition to the standard critical current density sensitivities, REBCO tapes are highly anisotropic, meaning their $J_{\mathrm{c}}$ depends heavily on the angle $\theta$ of the magnetic field with respect to the tape surface. An accurate evaluation of this angle is crucial for the definition of the required number of HTS tapes and, consequently, the overall cable size.

The scaling law assumed is based on CERN Fujikura 2014 formula and parameters [9], where the lowest critical current density occurs at $\theta = 0°$, i.e., when the magnetic field is perpendicular to the broad side of the tape.

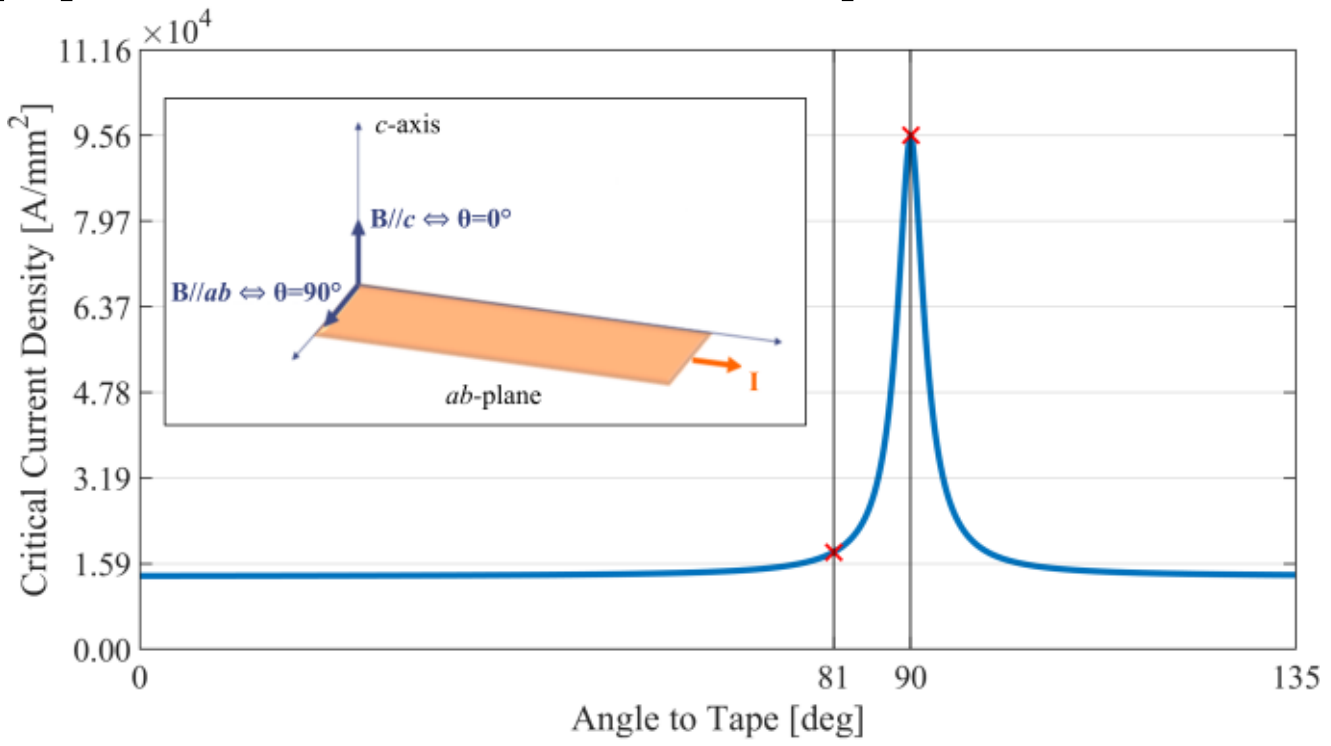

**Fig. 1.** Influence of the angle on the critical current density, at 16.5 T and 25 K for the selected scaling law. Decreasing the 90° angle of 10%, the current capacity decreases of around 81%. Higher the magnetic field and more spiked is the current density curve at 90°, and therefore steeper the decrease around this maximum point.

Two cable configurations are considered in the design: twisted and straight stacked tapes. In the twisted cables, the angle continuously changes along the twist pitch. Therefore, a conservative approach is adopted by assuming $\theta = 0°$, neglecting current redistribution effects. For stacks instead, one might initially assume an optimal orientation of $\theta = 90°$ with respect to the toroidal magnetic field. However, assuming a perfect alignment is excessively optimistic since the field is never purely toroidal and this would lead to an erroneous overestimation of the critical current density. At that orientation, even a minor angular deviation results in a severe drop in $J_{\mathrm{c}}$, as illustrated in Fig. 1. Thus, for stacked-type conductors, the critical current density is evaluated through a dedicated Magnetic module, detailed in the next paragraph.

### *B. Magnetic Module*

A magnetic 2D analysis is performed to estimate the magnetic field orientation at the inner leg. The computation is done analytically modelling the target inner leg as an infinite bar and the other coils’ legs as infinite filaments. Therefore, Durand’s complex formulation [10] is used to calculate the in-plane magnetic field components $B_{\mathrm{x}}$ and $B_{\mathrm{y}}$ of an infinite bar with a rectangular cross-section and uniform current density $J$, as follows:

$$B_{\mathrm{y}} + \mathrm{i}\, B_{\mathrm{x}} = \frac{\mu_0 J}{2\pi\, \mathrm{i}} \sum_{\mathrm{k}=1}^{4} (-1)^{\mathrm{k}+1} \left(z_{\mathrm{p}} - z_{\mathrm{k}}\right) \mathrm{Log}\left(z_{\mathrm{p}} - z_{\mathrm{k}}\right), \quad (1)$$

where the $z$ coordinate $(x, y)$ is expressed by the complex number:

$$z = x + \mathrm{i}\, y. \quad (2)$$

The variable $z_{\mathrm{p}}$ denotes the evaluation point while $z_{\mathrm{k}}$ represents the complex coordinates of the $\mathrm{k}^{\mathrm{th}}$ corner of the coil cross-section. This formulation, although not of immediate interpretation, significantly simplifies the computation. This expression is strictly valid only outside the current distribution or on its borders. For a $z_{\mathrm{p}}$ inside the WP, the cross-section is divided into two rectangles whose shared boundary passes through that point. The self-field is then superimposed to the one of the filaments, each carrying the current of a TF coil, to retrieve the total field. For the filaments the usual Ampère’s law is applied.

The toroidal magnetic field magnitude and orientation are then evaluated at the discretisation nodes. Through the scaling law, the minimum $J_{\mathrm{c}}$ and the corresponding nodes are computed, as in Fig. 2(a). These locations are defined as the *weak spots*, a concept that will be further explained in Section IV.

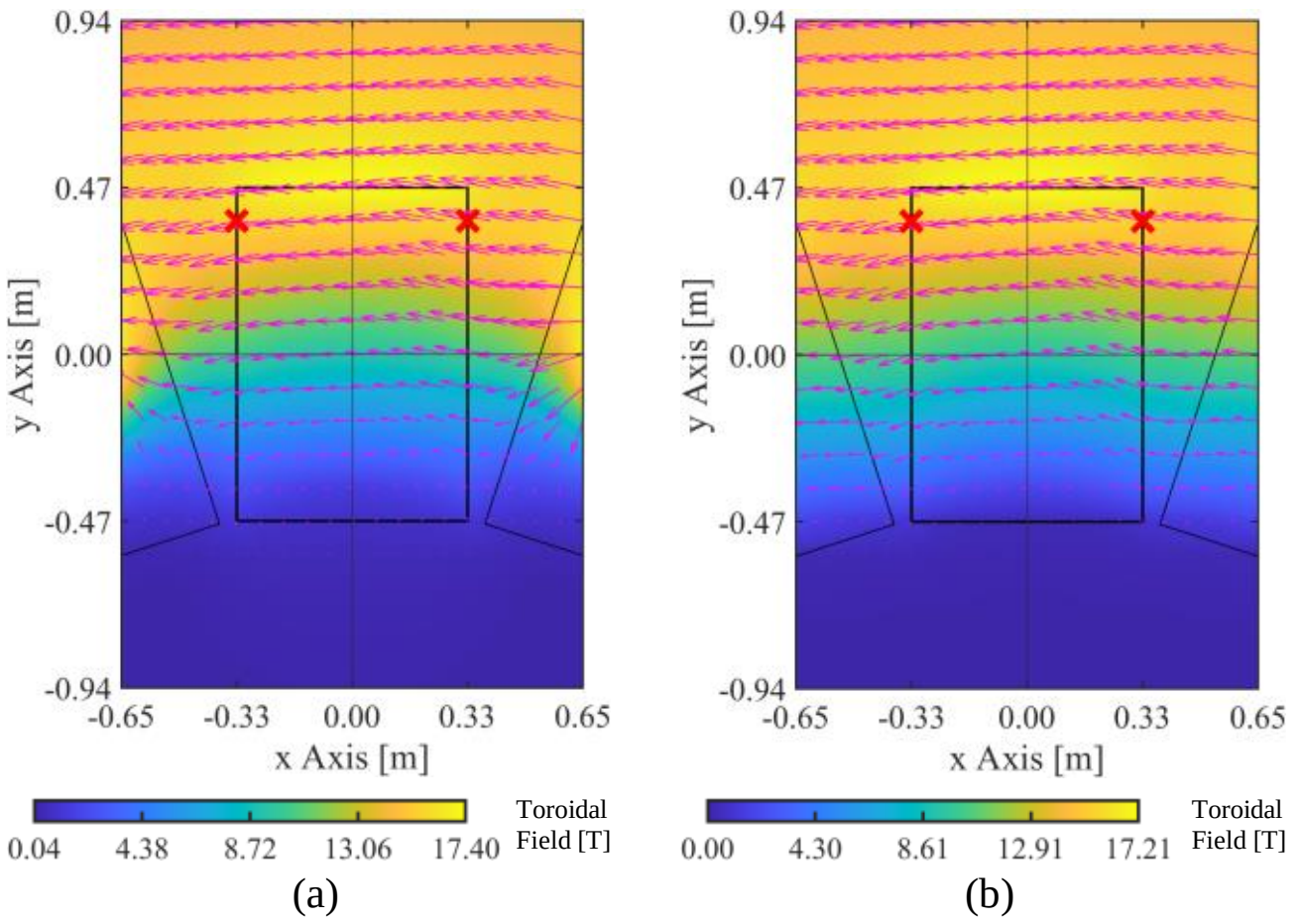

**Fig. 2.** Toroidal magnetic field evaluation at the inner legs for 121 probe nodes inside the WP; the pink arrows denote the field direction; the red crosses highlight the nodes with the minimum critical density current; the reference system is centred in the bar, with the *x*-axis in toroidal direction and *y*-axis in radial one; (a) first model, where the other coils’ inner legs are modelled by infinite filaments; (b) second model, where the other inner legs are infinite bars as well.

To obtain a more refined description of the magnetic field, a second model can be implemented: as illustrated in Fig. 2(b), considering all the inner legs as bars yields a more accurate map of the magnetic field in the equatorial section of the torus. However, the conclusions remain the same: the minimum critical current density in the second model results only ~2% higher, and the weak spot locations do not change. This justifies the use of the first model, which results to be simpler yet equally effective. Furthermore, increasing the density of the probe nodes confirms that the percentage difference between the two models remains constant, while the variance between different discretization steps is strictly $< 1\%$.

### *C. Conductor Geometry*

Once the critical current density has been defined, the conductor dimensions can be evaluated, given the operating current and individual component specifications. An ITER-like WP design [11] is adopted, wherein the conductors are inserted into Radial Plates (RPs) and sealed with Cover Plates (CPs) welded to the RP teeth.

As previously stated, two cable designs have been implemented: twisted and straight stacked tapes. These two reference models are illustrated in Fig. 3. However, the relevant outputs of this module are the components percentages within the conductor and the RP thicknesses. Defining the physical shape of the cable serves merely as a geometric reference to ensure a more realistic fit within the WP spacing. Nevertheless, from the same percentages one can model an alternative cable layout, provided that the final dimensions of the conductor cell are maintained to preserve the overall WP design.

### *D. Mechanical Configuration*

The comparison between wedging and bucking architectures in a tokamak configuration remains a subject of ongoing debate. Both choices exhibit benefits and drawbacks, making them both valuable candidates in a preliminary design phase and for a subsequent engineering refinement.

While the wedging configuration was the default baseline in MADMACS, the bucking option has now been integrated. In a bucking configuration, the inner legs of the TF coils rest against the outer surface of the Central Solenoid (CS), which directly supports the centring forces. Ideally, the energisation of the CS generates bursting forces that counterbalance the compression from the TF coils, thereby keeping CS hoop stresses low.

A major challenge of the bucking configuration is the management of the Out-Of-Plane forces (OOP). The TF torsion is in part transmitted to the CS through friction without the possibility of being handled by TF-TF interaction. Although OOP forces are neglected in the initial stage, they must be rigorously accounted in a more refined Finite Element (FE) approach later on. In particular, a direct coupling with the CIRCE toolbox [12], [13] enables cross-checking the mechanical compliance of the WP and investigating the coil behaviour under OOP forces as well, allowing a comparison within different magnetic cage designs (e.g., architectural choices, coils shapes) still in a fast parametric way.

In the bucking model, the conductor steel is subjected to two orthogonal stresses: a tensile hoop stress given by the bloating of the D-shape under in-plane forces, and a compressive centring stress derived from the radial integration of the Lorentz forces along the WP at the inner leg (formulae detailed in [14]). Toroidal compression is negligible as there is no wedging between the inner legs. Consequently, a thick casing nose is unnecessary, and the casing itself can be omitted entirely as it plays no structural role against external forces.

## III. TF Coil Design for SF-Plant

The MADMACS-TF methodology has been applied in the conceptualization phase of the SF-Plant tokamak. The main input parameters are reported in Table II. These data are derived both from the system code D0FUS and the chosen TF design approach. Finally, a coil shape is also given as first reference, to be further detailed in subsequent studies.

TABLE II
SF-Plant Inputs and Design Choices

| Input Parameter | Value |
| --- | --- |
| Number of coils | 20 |
| Maximum field | 16.5 T |
| External radius at inner leg | 3.150 m |
| Conductor current | 68388 A |
| Operating temperature | 20 K |
| Temperature margin | 5 K |
| Tape width | 10 mm |
| Tape thickness | 0.1 mm |
| REBCO layer thickness | 2 µm |
| Double pancake insulation | 1 mm |
| Insulation between double pancakes | 4 mm |
| Ground insulation | 8 mm |
| Maximum ground voltage | 5000 V |

### *A. Winding Pack Proposal*

The reference WP layout relies on twisted tapes cables, which are generally preferred, in particular considering the promising CORC®-like cables [15]. However, two parallel designs are investigated, including also the straight stack cable model. The objective is to perform a pure geometric and mechanical comparison between the two, neglecting other aspects.

TABLE III
Both SF-Plant WP Proposal Designs Data

| Output Parameter | Twisted | Stacked |
| --- | --- | --- |
| Number of HTS tapes in a cable | 252 | 208 |
| Copper cross-section in a cable | 786.9 $mm^2$ | 818.6 $mm^2$ |
| Jacket thickness | 1 mm | / |
| Insulation thickness | 1 mm | 1 mm |
| Steel percentage in WP | 54.8% | 52.5% |
| Number of pancakes | 10 | 10 |
| Number of turns per pancake | 19 | 19 |
| Coil inductance | 1.793 H | 1.748 H |
| Discharge time constant | 12.3 s | 12 s |
| WP toroidal length | 670 mm | 650 mm |
| WP radial length | 1030 mm | 939.7 mm |
| Radial stress | 563 MPa | 471 MPa |
| Axial stress | 405 MPa | 488 MPa |
| **Max Tresca stress** | 968 MPa | 959 MPa |
| **Max hotspot temperature** | 248 K | 251 K |

The steel considered is CHSN01 which exhibits a yield strength of 1500 MPa at cryogenic temperatures. With a safety factor of 1.5, the admissible stress for Tresca is 1000 MPa. A 0D adiabatic hotspot criterion is performed to evaluate the amount of copper for protection in case of quench. The hotspot temperature must remain below 250 K.

The resulting WPs preliminary output data are listed in Table III and they are displayed in Fig. 3.

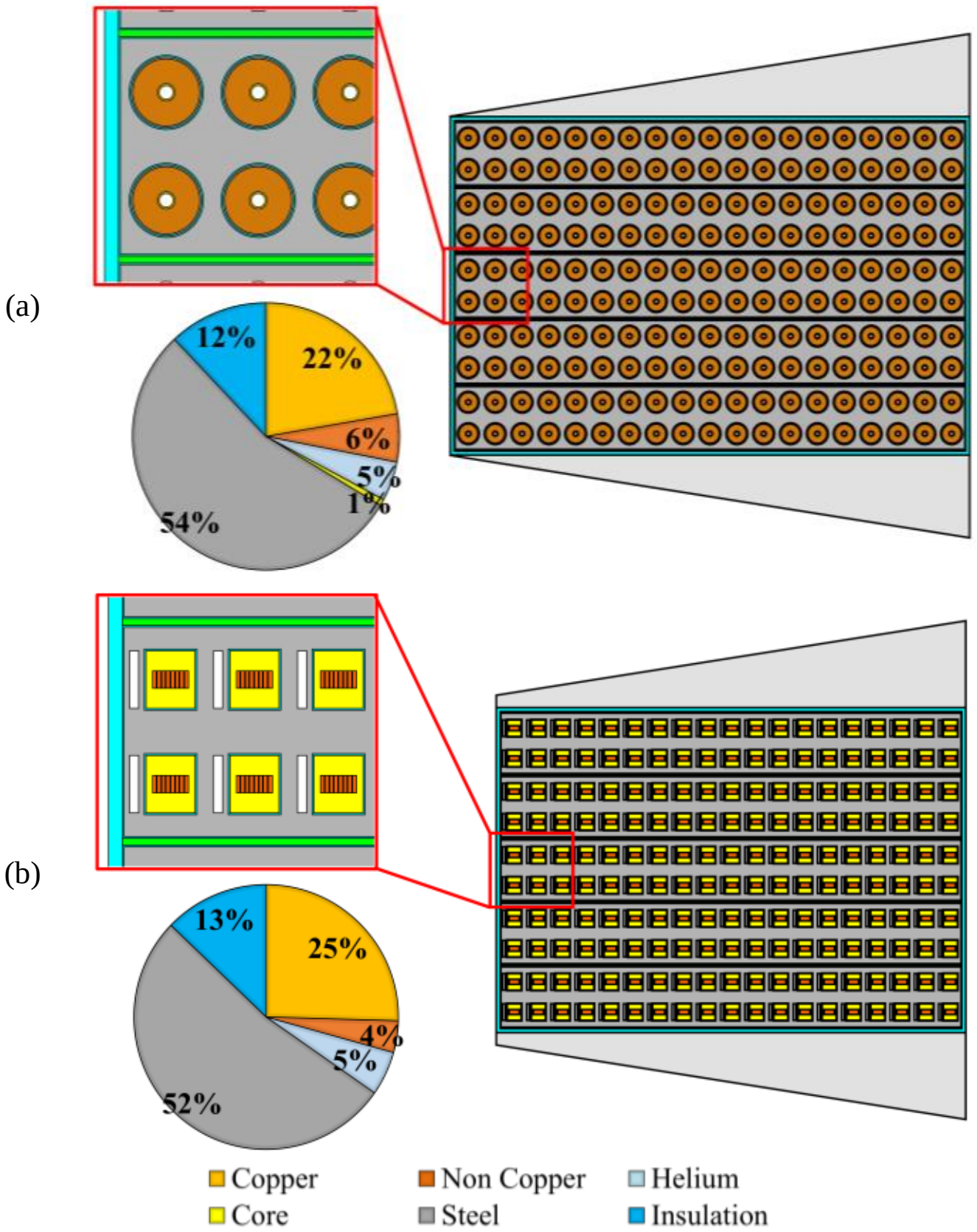

**Fig. 3.** SF-Plant WP design options and corresponding component percentages: (a) with twisted tapes cables; (b) with straight stack. The trapezoidal shape does not represent the casing, but only the available constrained space for the WP to not interact with the other nearby coils.

### *B. Preliminary Coil Shape Geometry*

A standard reference for the geometry of fusion magnets is the Princeton-D curve [16], designed to guarantee pure tension under in-plane electromagnetic loads, based on specific assumptions. Here it serves as a benchmark for the definition of an initial coil shape.

For manufacturability reasons, this ideal D-shape is approximated through a set of arcs that minimize the root-mean-square distance while constraining the height of both the inner leg segment and the overall coil. As shown in Fig. 4, there exists one minimum and, therefore, optimal values for the arcs angles that best approximate the shape. It is pointed out that this geometric fitting introduces abrupt changes in the radius of curvature, leading to a larger tension non-constancy along the coil. Therefore, in practical design, the coil’s geometry should not focus solely on geometric similarity, but rather prioritize the original objective of achieving a more uniform tension distribution [17]. Nevertheless, the coil profile can be further detailed in subsequent studies, as additional engineering constraints are integrated, i.e., Poloidal Field (PF) coils placement and structural support systems. The methodology illustrated here shows its validity also in next stages, since it permits the fit of any shape through arc elements.

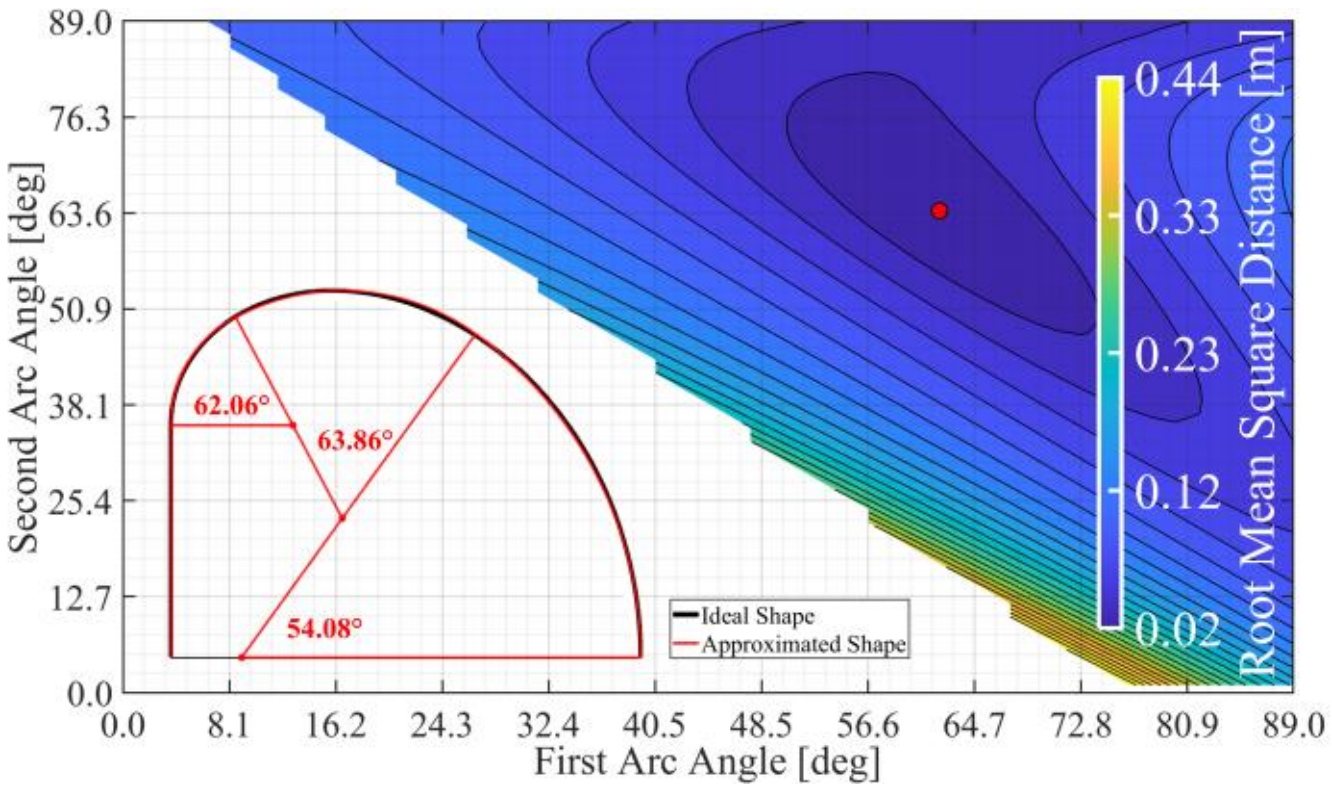

**Fig. 4.** Minimum of the root mean square distance between the reference shape (ideal D-shape) and the approximated one, with the relative angles and coil shape.

## IV. “Weak Spot” Analysis

Once the initial design is given, further analyses are conducted to validate the layout and to identify more optimal solutions. In this section, a more detailed magnetic study is performed to locate the *weak spot*, defined as the region where the critical current density is lowest. This information is used to conduct a direct comparison between the choice of twisted or stacked tapes configuration in terms of their critical current density. Therefore, the 2D magnetic model in MADMACS, intended for preliminary design screening, is here followed by validation of the selected designs using a 3D analysis.

The $J_c$ angular dependency must be rigorously accounted for in stacked tapes design [18]. Although the magnetic field peaks at the inner leg, the exact location of the weak spots is not immediately obvious, necessitating a comprehensive 3D model. Electromagnetic calculations on the TF conductors are performed using the TRAPS code [19]. All coils are modelled as bulk elements, except for the meshed one, where the single conductors are defined for higher accuracy. The analysis evaluates a plasma scenario magnetic field, modelling the monolithic CS, the six PFs and the plasma as well, with the data obtained through the NICE code [20]. Four specific instants are analysed in addition to the case where only the TF coils are energised. The results are shown in Fig. 5, from which the following observations are retrieved:

- The weak spot is always located approximately at the start of the first arc, where the magnetic field peaks; however, its exact position shifts within the section.
- Unlike LTS, due to the angular dependence of the critical current density, the weak spot is not necessarily located at the plasma-facing turns despite the generally higher magnetic field amplitude in that region.
- Over the course of the plasma scenario, the variation linked to the field angle increases, while the field magnitude and span within a pancake turn remain the same. The resulting critical current density exhibits increased oscillations in time.

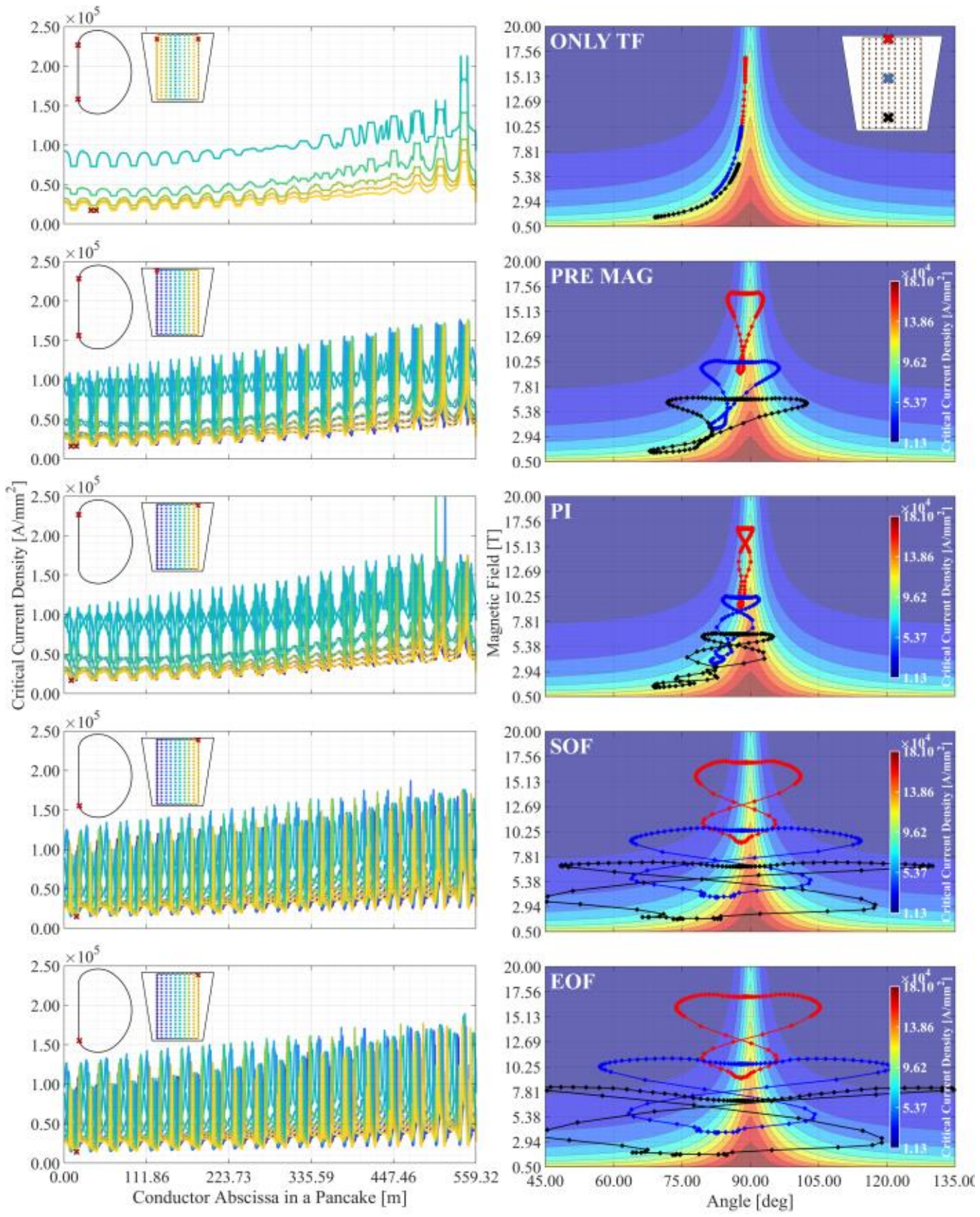

(a) (b)

**Fig. 5.** Weak spot analysis across four operational scenarios: only TF energised, pre-magnetisation (PRE-MAG), plasma initiation (PI), start of flat-top (SOF), and end of flat-top (EOF); (a) critical current density along the conductor abscissa in a pancake starting from plasma-facing cables; the mesh comprehends 19000 probe nodes located along the midline of the conductors; the red crosses represent the weak spots entity and location along the abscissa and the cross section; (b) representation of the behaviour of three reference turns in the operating conditions plane for the HTS.

Knowing the critical current $I_{\mathrm{c}}$ for different cases, a comparison can be made by evaluating the number of tapes required for a cable $N_{\mathrm{tapes}}$, assuming a fixed cable current $I_{\mathrm{cable}}$ and tapes dimensions as in Table II:

$$N_{\mathrm{tapes}} = \frac{I_{\mathrm{cable}}}{I_{\mathrm{c}}}. \tag{3}$$

Based on the results outlined in Table IV, the following observation can be made:

- The 2D analysis presented in Section II is conservative and computationally efficient (few seconds rather than hours) when considering the TF field alone.
- The assumption of a 90° field incidence (ideal stacked configuration) yields highly inaccurate predictions. The stacked configuration is, in fact, very close to 0°.
- Accounting for the other coils alters the operating conditions. Therefore, the MADMACS design alone for the stacks could not accurately grasp the necessary information for the dimensioning.

As a general conservative approach, the stacked model should be designed with the same critical current of the twisted one. The magnetic module in MADMACS is retained but loses its role in cable dimensioning.

TABLE IV
COMPARISON BETWEEN THE NECESSARY NUMBER OF TAPES

| Tapes configuration | Number of HTS tapes |
| --- | --- |
| Twisted ($\theta = 0°$) | 252 |
| Ideal stacked ($\theta = 90°$) | 36 |
| Stacked (MADMACS; only TF) | 208 |
| Stacked (TRAPS; only TF) | 199 |
| Stacked (TRAPS; PRE-MAG) | 216 |
| Stacked (TRAPS; PI) | 208 |
| Stacked (TRAPS; SOF) | 232 |
| Stacked (TRAPS; EOF) | 243 |

## V. CONCLUSION

The comparison between the two proposed designs for the WP of the TF coils for SF-Plant, conducted using MADMACS, led to the final choice of twisted-tape cables. Stacked design allows for a slightly more compact layout, not only due to the fewer tapes required (though this gain proved marginal, at least for the Fujikura tapes), but also for the absence of a jacket and of twisting itself. Even with the same number of tapes, the twisted option occupies ≈ 40% larger amount of cross-sectional area due to the pitch angle in the CORC. However, the current gain evaluated in the refined model is marginal and does not compensate the associated drawbacks, reinforcing the twisted-tape configuration as the preferred choice for subsequent design phases, also concerning the critical current density.

The location of the weak spot, where the critical current density is lowest, is strictly dependent on tape orientation. While the magnetic field amplitude across the TF coil is primarily dictated by the TF coils themselves, the field orientation is significantly influenced by the other coils. Ultimately, unlike in LTS where identifying the peak magnetic field magnitude is sufficient, in HTS it is crucial to determine where the combined effect of the magnetic field amplitude and incidence angle most severely degrades the critical current. This study on stacked tapes highlights the critical importance of correctly defining the field angle, which necessitates complex 3D models. However, such models are computationally expensive and impractical for preliminary design stages, which require fast yet reliable semi-analytical tools like MADMACS.

Future work will focus on design optimization, as well as more refined mechanical and hotspot analyses, ultimately leading to the finalization of the MADMACS coil design.